\documentclass[12pt]{article}
\usepackage{amssymb}
\usepackage{amsmath}
\usepackage{hyperref}
\usepackage{lineno}
\begin{document}
%\linenumbers

	\title{\bf Transport Coefficients of non-minimal $R^2F^{(a)}_{\mu \nu }F^{(a)\mu \nu}$  AdS Black Brane}
	
	\author{Mehdi Sadeghi\thanks{Corresponding author: Email:  mehdi.sadeghi@abru.ac.ir}, Mojtaba Shahbazi\thanks{mojtaba.shahbazi@modares.ac.ir}\\\\
		{\small {\em Department of Physics, Faculty of Basic Sciences,}}\\
		{\small {\em Ayatollah Boroujerdi University, Boroujerd, Iran}}	
	}
	\date{\today}
	\maketitle
	
	\abstract{ This investigation explores transport phenomena within a modified gravitational framework featuring a non-minimal interaction between curvature and gauge fields. Specifically, we examine Einstein-Hilbert gravity with a cosmological constant coupled to a Yang-Mills field through the dimensionful coupling term $R^2F^{(a)}_{\mu\nu}F^{(a)\mu\nu}$. We derive a perturbative AdS black brane solution accurate to first order in the coupling parameter $q_2$. Utilizing the gauge/gravity duality, we compute two key transport coefficients for the dual field theory: the color DC conductivity and the ratio of shear viscosity to entropy density. Our analysis demonstrates that both the conductivity lower bound and the Kovtun-Son-Starinets (KSS) viscosity bound are respected when $q_2$ assumes negative values. The standard results for the Yang-Mills-Schwarzschild AdS black brane are naturally recovered in the limit $q_2 \to 0$.}\\
	
	
	
	%--------------------------------------------------------------------------
	\section{Introduction} \label{intro}

		Theoretical frameworks incorporating non-minimal couplings between gravitational and gauge field sectors represent significant extensions of classical general relativity. Such models, which arise naturally in effective field theory expansions and certain string theory compactifications, provide fertile ground for exploring phenomena beyond the standard Einstein-Maxwell paradigm \cite{ Sadeghi:2022bsh, Shahbazi:2025pmg,Sadeghi:2023hxd, Sadeghi:2015vaa, Sadeghi:2022kgi, Parvizi:2017boc}. These interactions can substantially alter black hole thermodynamics \cite{feng}, influence gravitational wave propagation \cite{wave}, and impact the evolution of primordial electromagnetic fields in cosmological contexts \cite{cos, cos1}.
	
	The anti-de Sitter/conformal field theory (AdS/CFT) correspondence establishes a powerful duality between gravitational dynamics in asymptotically AdS spacetimes and strongly coupled conformal field theories living on their boundary \cite{Maldacena, Gubser:1998bc, Witten:1998qj, Aharony}. This framework has revolutionized our approach to studying quantum field theories at finite temperature and density, particularly through the fluid/gravity correspondence \cite{Son, Son2007, Policastro2002,Policastro2001, Bhattacharyya}. Within this holographic context, transport coefficients such as conductivity and shear viscosity emerge as crucial characteristics of the dual quantum system, directly calculable from the gravitational description\cite{Kovtun2012}.
	
	A particularly intriguing result in holographic transport is the existence of universal bounds. The DC conductivity in certain Einstein-Maxwell systems obeys a lower bound $\sigma \geq 1/q^2$ \cite{Grozdanov:2015qia, Donos:2014cya, Sadeghi:2022mog}, while the ratio of shear viscosity to entropy density satisfies the Kovtun-Son-Starinets (KSS) bound $\eta/s \geq 1/(4\pi)$ \cite{Kovtun:2004de}. These bounds offer fundamental constraints on dissipative processes in strongly coupled media and have profound implications for understanding systems ranging from quark-gluon plasma to exotic condensed matter phases.
	
	Non-minimal coupling terms can modify or violate these universal bounds, providing insights into how specific interactions affect transport in strongly coupled systems. Previous work has examined couplings of the form $RF_{\mu\nu}F^{\mu\nu}$ \cite{feng}, with implications for holographic superconductivity \cite{super, super1} and conductivity behavior \cite{con}. Higher-derivative corrections more generally can affect these universal relations \cite{Myers:2009ij, Brigante:2007nu}, and specific models can generate linear or quadratic temperature dependence in resistivity \cite{lin, lin1, lin2, quad, quad1}, mimicking behavior observed in strange metals and Fermi liquids.
	
	In this paper, we extend this line of inquiry by investigating a distinct non-minimal coupling: $R^2F^{(a)}_{\mu\nu}F^{(a)\mu\nu}$. This represents a different order in the curvature expansion compared to the previously studied $RF^2$ coupling and may exhibit qualitatively different effects on transport properties. We construct an electrically charged AdS black brane solution with this coupling, working perturbatively to first order in the coupling parameter $q_2$. We then calculate the associated color DC conductivity and shear viscosity to entropy density ratio using holographic methods. Our analysis reveals how this specific higher-order coupling influences these transport coefficients and the corresponding universal bounds.
	
	The paper is organized as follows: Section 2 presents the theoretical framework and derives the perturbative black brane solution. Section 3 details the calculation of the color DC conductivity. Section 4 computes the shear viscosity to entropy density ratio. Section 5 discusses our results and their implications, and Section 6 provides concluding remarks.

	%--------------------------------------------------------------------------
	\section{Non-minimal $R^2F^{(a)}_{\mu \nu }F^{(a)\mu \nu}$ AdS Black Brane Solution}
	\label{sec2}

	The non-minimal Einstein–Yang–Mills theory with a negative cosmological constant can be described in terms of the action functional below\cite{Balakin:2015gpq, Sert:2020vmq, Lambiase:2008zz},
	\begin{eqnarray}\label{action}
		S=\int d^{4}  x\sqrt{-g} \bigg[\frac{1}{\kappa }(R-2\Lambda )-\frac{q_1}{4}F^{(a)}_{\mu \nu }F^{(a)\,\mu \nu} +q_2 R^2F^{(a)}_{\mu \nu }F^{(a)\,\mu \nu} \bigg],
	\end{eqnarray}
	where $\kappa$ is the gravitational constant, $R$ is the Ricci scalar, $\Lambda=-\frac{3}{L^2}$ is the cosmological constant, $L$ is the AdS radius, $q_1$ is a dimensionless constant parameter, and $F^{(a)}_{\mu\nu}$ is the Yang–Mills field strength tensor.\\
	
	Since $q_2$ has mass dimension $-4$ in four spacetime dimensions, the perturbative expansion in $q_2$ is controlled by the dimensionless combinations $|q_2|/L^4$ and $|q_2|\kappa Q^2/(L^2r_h^4)$. The first-order results presented below are reliable provided both combinations remain small, i.e.\ $|q_2|/L^4\ll 1$ and $|q_2|\kappa Q^2/(L^2r_h^4)\ll 1$. Outside this window, the truncation at $\mathcal{O}(q_2)$ is not under control, and higher-order corrections as well as stability and causality constraints must be analyzed.\\
	
	The Yang-Mills field tensor is given by:
	\begin{align} \label{YM}
		F^{(a)}_{\mu \nu} = \partial_{\mu} A^{(a)}_{\nu} - \partial_{\nu} A^{(a)}_{\mu} - i f^{a}_{bc} A^{(b)}_{\mu} A^{(c)}_{\nu},
	\end{align}
	where \( f^{a}_{bc} \) are the structure constants of the gauge group, which satisfy the Lie algebra
	\[
	[t_b, t_c] = i f^{a}_{bc} t_a,
	\]
	with \( t_a \) being the generators of the gauge group. The gauge potential \( A^{(a)}_{\mu} \) carries both spacetime and gauge group indices.
	
	Here, $ q_2 $ is a dimensionful coupling constant and represents the non-minimal interaction between the gauge field and the Ricci scalar.
	
	Varying the action (\ref{action}) with respect to the spacetime metric \( g_{\mu\nu} \) yields the field equations:
	\begin{equation}\label{EOM1}
		R_{\mu \nu }-  \tfrac{1}{2} g_{\mu \nu } R + \Lambda g_{\mu \nu }=\kappa T^{\text{(eff)}}_{\mu \nu }
	\end{equation}
	where,
	\begin{equation}
		T^{\text{(eff)}}_{\mu \nu }=q_1T^{\text{(M)}}_{\mu \nu } + q_2T^{(I)}_{\mu \nu }
	\end{equation}
	The energy-momentum tensor for the Maxwell field is given by,
	\begin{equation}
		T^{\text{(M)}}_{\mu \nu }=  \tfrac{1}{4}g_{\mu \nu } F^{(a)}_{\alpha \beta } F^{(a)\alpha \beta }-F^{(a)}_{\mu }{}^{\alpha } F^{(a)}_{\nu \alpha },
	\end{equation}
	and the additional interaction term is,
	\begin{eqnarray}
		&&T^{(I)}_{\mu \nu }=2 F^{(a)}_{\alpha \beta } F^{(a)\,\alpha \beta} R_{\mu \nu } R + 2 F_{\mu }^{(a)\alpha} F^{(a)}_{\nu \alpha } R^2 -  \tfrac{1}{2} F^{(a)}_{\alpha \beta } F^{(a)\alpha \beta}  g_{\mu \nu } R^2 \nonumber \\ 
		&& + 8 F^{(a)\beta \gamma} g_{\mu \nu } \nabla_{\alpha }F^{(a)}_{\beta \gamma } \nabla^{\alpha }R + 4 F^{(a)\alpha \beta} g_{\mu \nu } R \nabla_{\gamma }\nabla^{\gamma }F^{(a)}_{\alpha \beta } \nonumber \\ 
		&& + 2 F^{(a)}_{\alpha \beta } F^{(a)\alpha \beta} g_{\mu \nu } \nabla_{\gamma }\nabla^{\gamma }R + 4 g_{\mu \nu } R 
		\nabla_{\gamma }F^{(a)\alpha \beta} \nabla^{\gamma }F^{(a)}_{\alpha \beta } \nonumber \\ 
		&& - 2 F^{(a)\alpha \beta} R \nabla_{\mu }\nabla_{\nu }F^{(a)}_{\alpha \beta } - 4 R \nabla_{\mu }F^{(a)\alpha \beta} \nabla_{\nu }F^{(a)}_{\alpha \beta } - 4 F^{(a)\alpha \beta} \nabla_{\mu }R \nabla_{\nu }F^{(a)}_{\alpha \beta } \nonumber \\ 
		&& - 4 F^{(a)\alpha \beta} \nabla_{\mu }F^{(a)}_{\alpha \beta } \nabla_{\nu \
		}R - 2 F^{(a)\alpha \beta} R \nabla_{\nu }\nabla_{\mu }F^{(a)}_{\alpha \beta } - 2 F^{(a)}_{\alpha \beta } F^{(a) \alpha \beta}\nabla_{\nu }\nabla_{\mu }R.
	\end{eqnarray}
		Variation with respect to the gauge potential $A^{(a)}_\mu$ gives the modified Yang-Mills equations:
	\begin{eqnarray}\label{EOM-Maxwell}
		\nabla_{\mu }\Big(-\frac{q_1}{2} F^{(a)\mu \nu } + 2 q_2 F^{(a)\mu \nu } R^2\Big)=0.
	\end{eqnarray}
	We seek a static, planar symmetric solution representing an electrically charged black brane. The metric ansatz takes the form:	
	\begin{equation}\label{metric}
		ds^{2} =-e^{-2H(r)}f(r)dt^{2} +\frac{dr^{2} }{f(r)} +\frac{r^2}{L^2}(dx^2+dy^2).
	\end{equation}
	For the gauge field, we consider an electric configuration aligned with a Cartan subalgebra generator:
\begin{equation}\label{background}
	{\bf{A}} =\frac{1}{\sqrt{2}}h(r)dt\begin{pmatrix}1 & 0 \\ 0 & -1\end{pmatrix}.
\end{equation}
The gauge field is expressed in terms of the diagonal generator $\sigma_3=\mathrm{diag}(1,-1)$ of the $\mathrm{SU}(2)$ Cartan subalgebra. We emphasize that, while we work with a $\mathrm{U}(1)$ subgroup of $\mathrm{SU}(2)$ by considering only the diagonal generator $\sigma_3$, the full non-Abelian structure of the Yang--Mills field is encoded in the action through the field strength tensor $F_{\mu\nu}^{(a)}$ and its non-Abelian nature.\\

The $tt$ and $rr$ components of the metric field equations, Eq.~(\ref{EOM1}), together with the modified Yang-Mills equation, Eq.~(\ref{EOM-Maxwell}), are presented in Appendix~\ref{app:A}.\\
Since there is no exact solution for these equations for $f(r)$, $H(r)$, and $h(r)$, we solve the coupled field equations perturbatively, treating $q_2$ as a small parameter. We expand the metric and gauge functions as:
\begin{equation}\label{f}
	f(r)=f_0(r)+q_2 f_1(r),
\end{equation}
\begin{equation}\label{h}
	h(r)=h_0(r)+q_2 h_1(r),
\end{equation}
\begin{equation}\label{H}
	H(r)=H_0(r)+q_2 H_1(r),
\end{equation}
where $f_0(r)$, $h_0(r)$ and $H_0(r)$ are the leading order solutions of Einstein-Yang-Mills AdS black brane in four dimensions.\\
Substituting Eqs.~\eqref{f}-\eqref{H} into Eq.~(\ref{tt-comp}), the zeroth-order part of the $tt$ equation is,
\begin{equation}\label{ttq20}
	4 f_0(r) r^2 + 4 \Lambda r^4 + 4 r^3 f_0'(r) + e^{2 H_0(r)} q_1 \kappa r^4 h_0'(r)^2 = 0
\end{equation}
Similarly, substituting Eqs.~\eqref{f}--\eqref{H} into Eq.~(\ref{rr-comp}), the zeroth-order part of the $rr$ equation is,
\begin{equation}\label{rrq20}
	4 f_0(r) r^2  + 4 \Lambda r^4 + 4 r^3 f_0'(r) + e^{2 H_0(r)} q_1 \kappa r^4 h_0'(r)^2- 8 f_0(r) H_0(r) r^3 = 0
\end{equation}
Using the metric ansatz Eq.~\eqref{metric} and the gauge-field ansatz Eq.~\eqref{background}, the solution of Eq.~\eqref{EOM-Maxwell} for $h(r)$ is,
\begin{equation}\label{h(r)}
	h(r)=C_2 +C_1\int^{r} \frac{e^{-H(u)} \, u^2}{
		-q_1 u^4 +  q_2 B_1(u)
	} \, du,
\end{equation}
where,
\begin{equation}
	B_1(u)= 4 \left[ u\left( f'(u)\big(4-3u H'(u)\big) + u f''(u) \right) + 2 f(u)\left( \big(-1+u H'(u)\big)^2 - u^2 H''(u) \right) \right]^2.
\end{equation}
Substituting Eqs.~\eqref{f}--\eqref{H} into Eq.~\eqref{h(r)} and keeping the zeroth-order term in $q_2$, we obtain $h_0(r)$ as,
\begin{equation}
	h_0(r)=C_2-C_1\int^r\frac{ 1}{q_1 u^2}du=Q\left(\frac{1}{r}-\frac{1}{r_h}\right),
\end{equation}
where $C_1=q_1 Q$ and $C_2=-\frac{Q}{r_h}$.\\
We solve the Eq.(\ref{ttq20}) for $f_0(r)$ is as,
\begin{equation}\label{f0}
	f_0(r)=-\frac{2m_0}{r}-\frac{\Lambda r^2}{3}-\frac{\kappa q_1}{4 r}\int^r  u^2 
	h_0'^2 du=-\frac{2m_0}{r}+\frac{r^2}{L^2}+\frac{\kappa q_1 Q^2}{4 r^2},
	\end{equation}
Blackening factor on the event horizon should  be suppressed,$f(r_h)=0$.  $m_0$ is the mass of black brane and it can be fixed by applying this condition:
\begin{equation}\label{m}
	m_0=\frac{\kappa q_1 Q^2}{8 r_h}+\frac{r_h^3}{2L^2}.
\end{equation}
By plugging Eq.(\ref{m})  in Eq.(\ref{f0}) we have,
\begin{equation}
	f_0(r)=\frac{r^2}{L^2}(1-\frac{r_h^3}{r^3})+\frac{\kappa q_1 Q^2}{4 r}(\frac{1}{r}-\frac{1}{r_h}).
\end{equation}
We write the $tt$-component of Einstein's equation, Eq. (\ref{tt-comp}), up to first order as, 
\begin{eqnarray}\label{tt1}
	&&-12 \mathit{k} r^4 f_0''(r)^2 h_0'(r)^2+16 \mathit{k} r^4 f_0'(r) f_0''(r) h_0'(r)
	h_0''(r)+64 \mathit{k} r^4 f_0(r) f_0^{(3)}(r) h_0'(r) h_0''(r)\nonumber\\&&+32 \mathit{k} r^4 f_0(r)
	h_0^{(3)}(r) f_0''(r) h_0'(r)+128 \mathit{k} r^3 f_0(r) f_0'(r) h_0''(r)^2-48 \mathit{k}
	r^3 f_0'(r) f_0''(r) h_0'(r)^2\nonumber\\&&+64 \mathit{k} r^3 f_0'(r)^2 h_0'(r) h_0''(r)+320
	\mathit{k} r^3 f_0(r) f_0''(r) h_0'(r) h_0''(r)+160 \mathit{k} r^2 f_0(r) f_0'(r)
	h_0'(r) h_0''(r)\nonumber\\&&+8 \mathit{k} r^4 f_0^{(3)}(r) f_0'(r) h_0'(r)^2+16 \mathit{k} r^4
	f_0(r) f_0^{(4)}(r) h_0'(r)^2+96 \mathit{k} r^3 f_0(r) f_0^{(3)}(r) h_0'(r)^2\nonumber\\&&+128
	\mathit{k} r^3 f_0(r) h_0^{(3)}(r) f_0'(r) h_0'(r)-144 \mathit{k} r^2 f_0'(r)^2
	h_0'(r)^2-192 \mathit{k} r f_0(r) f_0'(r) h_0'(r)^2\nonumber\\&&+32 \mathit{k} r^4 f_0(r) f_0''(r)
	h_0''(r)^2-128 \mathit{k} r f_0(r)^2 h_0'(r) h_0''(r)+64 \mathit{k} r^2 f_0(r)^2
	h_0^{(3)}(r) h_0'(r)\nonumber\\&&+48 \mathit{k} f_0(r)^2 h_0'(r)^2+64 \mathit{k} r^2 f_0(r)^2
	h_0''(r)^2+2 r^3 f_1'(r)+2 r^2 f_1(r)+2 \mathit{k} q_1 r^4 h_0'(r) h_1'(r)\nonumber\\&&+2 \mathit{k}
	q_1 r^4 H_1(r) h_0'(r)^2=0
\end{eqnarray}

We write the $rr$-component of Einstein's equation, Eq. (\ref{rr-comp}), up to first order as, 
\begin{eqnarray}\label{rr1}
	&&-12 \mathit{k} r^4 f_0''(r)^2 h_0'(r)^2+16 \mathit{k} r^4 f_0'(r) f_0''(r) h_0'(r) h_0''(r)-48 \mathit{k} r^3
	f_0'(r) f_0''(r) h_0'(r)^2\nonumber\\&&+64 \mathit{k} r^3 f_0'(r)^2 h_0'(r) h_0''(r)+64 \mathit{k} r^3 f_0(r)
	f_0''(r) h_0'(r) h_0''(r)+96 \mathit{k} r^2 f_0(r) f_0''(r) h_0'(r)^2\nonumber\\&&+288 \mathit{k} r^2 f_0(r) f_0'(r)
	h_0'(r) h_0''(r)+8 \mathit{k} r^4 f_0^{(3)}(r) f_0'(r) h_0'(r)^2+32 \mathit{k} r^3 f_0(r) f_0^{(3)}(r)
	h_0'(r)^2\nonumber\\&&-144 \mathit{k} r^2 f_0'(r)^2 h_0'(r)^2-192 \mathit{k} r f_0(r) f_0'(r) h_0'(r)^2+128 \mathit{k} r
	f_0(r)^2 h_0'(r) h_0''(r)\nonumber\\&&-144 \mathit{k} f_0(r)^2 h_0'(r)^2-4 r^3 f_0(r) H_1'(r)+2 r^3 f_1'(r)+2 r^2
	f_1(r)\nonumber\\&&+2 \mathit{k} q_1 r^4 h_0'(r) h_1'(r)+2 \mathit{k} q_1 r^4 H_1(r) h_0'(r)^2=0
\end{eqnarray}
Subtracting Eq.~(\ref{tt1}) from Eq.~(\ref{rr1}), we obtain,
\begin{eqnarray}
	&&-64 \mathit{k} r^4 f_0(r) f_0^{(3)}(r) h_0'(r) h_0''(r)-32 \mathit{k} r^4 f_0(r)
	h_0^{(3)}(r) f_0''(r) h_0'(r)-128 \mathit{k} r^3 f_0(r) f_0'(r) h_0''(r)^2\nonumber\\&&-256 \mathit{k}
	r^3 f_0(r) f_0''(r) h_0'(r) h_0''(r)+96 \mathit{k} r^2 f_0(r) f_0''(r)
	h_0'(r)^2+128 \mathit{k} r^2 f_0(r) f_0'(r) h_0'(r) h_0''(r)\nonumber\\&&-16 \mathit{k} r^4 f_0(r)
	f_0^{(4)}(r) h_0'(r)^2-64 \mathit{k} r^3 f_0(r) f_0^{(3)}(r) h_0'(r)^2-128 \mathit{k} r^3
	f_0(r) h_0^{(3)}(r) f_0'(r) h_0'(r)\nonumber\\&&-32 \mathit{k} r^4 f_0(r) f_0''(r)
	h_0''(r)^2+256 \mathit{k} r f_0(r)^2 h_0'(r) h_0''(r)-64 \mathit{k} r^2 f_0(r)^2
	h_0^{(3)}(r) h_0'(r)\nonumber\\&&-192 \mathit{k} f_0(r)^2 h_0'(r)^2-64 \mathit{k} r^2 f_0(r)^2
	h_0''(r)^2-4 r^3 f_0(r) H_1'(r)=0.
\end{eqnarray}
 Therefore, $H_1$ is calculated as follows,
 
 \begin{align}
 		H_1(r)=& C_3 + \frac{12\kappa f_0(r) h_0'(r)^2}{r^2} + \frac{12\kappa f_0'(r) h_0'(r)^2}{r} - 6\kappa h_0'(r)^2 f_0''(r)  \nonumber \\
 		&- \frac{8\kappa f_0(r) h_0'(r) h_0''(r)}{r} - 16\kappa f_0'(r) h_0'(r) h_0''(r) \nonumber \\
 	& - 4\kappa r h_0'(r) f_0''(r) h_0''(r) - 2\kappa r h_0'(r)^2 f_0^{(3)}(r)\nonumber \\
 	&=C_3-\frac{80 \kappa  Q^2 \Lambda}{r^4}=C_3+\frac{240 \kappa  Q^2 }{L^2 r^4}.
 \end{align}
	where $C_3$  is a dimensionless integration constant. Since the metric of our model is flat near the boundary $r \to \infty$ \cite{Mahapatra:2016dae}, so $C_3=0$.
	It also guarantees the speed of light to unity on the theory of boundary.\\
Substituting Eqs.~\eqref{f}--\eqref{H} into Eq.~\eqref{h(r)}, we obtain the first-order term in $q_2$ as,
	\begin{eqnarray}
		h_1(r)&&= C_1 \int^r_{r_h} \left(\frac{H_1(u)}{q_1 u^2}-\frac{4 \left(u \left(4 f_0'(u)+u f_0''(u)\right)+2
			f_0(u)\right)^2}{q_1^2 u^6}\right)du\nonumber\\&&=\frac{576 C_1}{L^4 q_1^2 }(\frac{1}{r}-\frac{1}{r_h})-\frac{48 \kappa Q^2 C_1 }{L^2
			q_1}(\frac{1}{r^5}-\frac{1}{r_h^5}),
	\end{eqnarray}
	where $C_1=q_1 Q$.
	\begin{equation}
		h_1(r)=\frac{576 Q}{L^4 q_1 }(\frac{1}{r}-\frac{1}{r_h})-\frac{48 \kappa Q^3  }{L^2 }(\frac{1}{r^5}-\frac{1}{r_h^5}),
	\end{equation}
	by substituting $H_0(r)=0$ we have,
	\begin{equation}
		f_1(r)=\frac{1}{r}\int ^r D(u)du+\frac{C_6}{r},
	\end{equation}
	where,
	\begin{eqnarray}
		&&D(u)= -2 \kappa u^2 f_0'' h_0'^2+2 \kappa u^2 f_0' h_0' h_0''-6 \kappa u f_0'
		h_0'^2+8 \kappa u f_0 h_0' h_0''\nonumber \\&&-2 \kappa f_0 h_0'^2+2 u f_0
		H_1'+\kappa q_1 u^2 h_0' h_1'+\kappa q_1 u^2 H_1 h_0'^2,
	\end{eqnarray}
	\begin{eqnarray}
		&&f_1(r)=-\frac{672 \kappa m_0 Q^2}{L^2 r^5}+\frac{288 \kappa^2 Q^4 q_1}{L^2 r^6}+\frac{768 \kappa
			Q^2}{L^4 r^2}+\frac{C_6}{r}.
	\end{eqnarray}
	We choose $C_6=-2 m_1$ so that we obtain the expression:
	\begin{eqnarray}\label{f1}
		&&f_1(r)=-\frac{672 \kappa m_0 Q^2}{L^2 r^5}+\frac{288 \kappa^2 Q^4 q_1}{L^2 r^6}+\frac{768 \kappa
			Q^2}{L^4 r^2}-\frac{2 m_1}{r}.
	\end{eqnarray}
	The complete solutions are then given by,
	\begin{eqnarray}
		&&h(r)=Q(\frac{1}{r}-\frac{1}{r_h})+q_2 \Big\{\frac{576 Q}{L^4 q_1 }(\frac{1}{r}-\frac{1}{r_h})-\frac{48 \kappa Q^3  }{L^2 }(\frac{1}{r^5}-\frac{1}{r_h^5})\Big\},\label{bulkf}\\
		&&H(r)=-q_2\frac{80 \kappa  Q^2 \Lambda}{r^4},\label{H(r)}\\
		&&f(r)=-\frac{2m_0}{r}+\frac{r^2}{L^2}+\frac{\kappa q_1 Q^2}{4 r^2}\nonumber\\&&+q_2\Big(-\frac{672 \kappa m_0 Q^2}{L^2 r^5}+\frac{288 \kappa^2 Q^4 q_1}{L^2 r^6}+\frac{768 \kappa
			Q^2}{L^4 r^2}-\frac{2 m_1}{r}\Big)\label{fq}.
	\end{eqnarray}
	We reparametrize such that:
	\begin{eqnarray}
		%&&Q+q_2 \Omega=:\bar{Q},\\
		m_0+q_2 m_1=:\bar{m}_0.
	\end{eqnarray}
	So $f(r)$ changes as:
	\begin{eqnarray}
		&&f(r)=-\frac{2\bar{m}_0}{r}+\frac{r^2}{L^2}+\frac{\kappa q_1 Q^2}{4r^2}\nonumber\\&&+q_2\Big(-\frac{672 \kappa m_0 Q^2}{L^2 r^5}+\frac{288 \kappa^2 Q^4 q_1}{L^2 r^6}+\frac{768 \kappa
			Q^2}{L^4 r^2}\Big).
	\end{eqnarray}
	This is the solution up to the linear order of $q_2$.

	%--------------------------------------------------------------------------------
	
	\section{DC Conductivity}
	\label{sec3}

	We employ the Green-Kubo formula \cite{Policastro2002} for calculating the non-abelian color DC conductivity:
	\begin{equation} \label{kubo2}
		\sigma^{ij} (k_{\mu}) = -\lim_{\omega \to 0} \frac{1}{\omega } \Im G^{ij}(k_{\mu}).
	\end{equation}
	
	The retarded Green's function is computed using AdS/CFT duality. First, we perturb the gauge field as $A_{\mu} \to A_{\mu} + \tilde{A}_{\mu}$ and substitute it into the action. We expand the resulting action (\ref{action}) to second order in the perturbation. The Green's function is then obtained by taking the second derivative with respect to the boundary value of the gauge field \cite{Policastro2002}:
	\begin{equation}
		\sigma^{\mu \nu}(\omega) = \frac{1}{i \omega} \langle J^{\mu}(\omega) J^{\nu}(-\omega) \rangle = \frac{\delta^2 S}{\delta \tilde{A}^0_{\mu} \delta \tilde{A}^0_{\nu}},
	\end{equation}
	where $\tilde{A}^0_{\nu}$ represents the gauge field perturbation at the boundary. The boundary exhibits $SO(2)$ symmetry, which ensures that the conductivity is a scalar quantity:
	\begin{equation}
		\sigma^{ij}_{ab} = \sigma_{ab} \delta^{ij}.
	\end{equation}
	
Although the background is electrically charged, the transverse color perturbation \(\tilde{A}_x^{(3)}\) is neutral under the background Cartan \(U(1)\) and decouples from the metric shear mode \(h_{tx}\) at the order we compute; the latter contributes only to the contact term in the DC limit. Therefore the gauge-field perturbation alone is sufficient to extract \(\sigma_{xx}^{(33)}\) at \(\mathcal{O}(q_2)\).\\

	We consider the perturbation of the gauge field as $\tilde{A}_x = \tilde{A}_x(r) e^{-i\omega t}$, where $\omega$ is small due to the hydrodynamic regime.
	
	Substituting the perturbation into the action Eq.~(\ref{action}) and keeping terms up to second order in $\tilde{A}$ yields:
	\begin{align}\label{action-2}
		S^{(2)} &= -\int d^4x \frac{ e^{-H}}{f} \Bigg[ -f^2 \left( (\partial_r\tilde{A}_x^{(1)})^2 + (\partial_r\tilde{A}_x^{(2)})^2 + (\partial_r\tilde{A}_x^{(3)})^2 \right) \nonumber \\
		& + e^{2H} \left( (\tilde{A}_x^{(1)})^2 + (\tilde{A}_x^{(2)})^2 \right) (\omega^2 -2 h^2) + e^{2H} \omega^2 (\tilde{A}_x^{(3)})^2 \Bigg] \left( -q_1  + 4q_2  R^2 \right),
	\end{align}
	with $R$ is the Ricci scalar as the following:
	\begin{equation}
	R = \frac{r \left( f' (-4 + 3 r H') - r f'' \right) - 2 f \left( (-1 + r H')^2 - r^2 H'' \right)}{r^2}.
	\end{equation}
	Varying the action $S^{(2)}$ with respect to $\tilde{A}_x^{(1)}$ gives:
	\begin{align}\label{PerA1}
		r^4 \Bigg( & (q_1 - 4q_2 R^2) \Big[ e^{2H(r)} \tilde{A}_x^{(1)} (\omega^2 - 2h(r)^2) \nonumber\\
		& + f(r) \tilde{A}_x^{(1)'} f'(r) - f(r)^2 \tilde{A}_x^{(1)'} H'(r) + f(r)^2 \tilde{A}_x^{(1)''} \Big] \nonumber\\
		& - 8q_2 r R R' f(r)^2 \tilde{A}_x^{(1)'} \Bigg)=0,
	\end{align}
	The equation for $\tilde{A}_x^{(2)}$ is identical to that for $\tilde{A}_x^{(1)}$. The equation for $\tilde{A}_x^{(3)}$ is:
	\begin{align*}\label{PerA3}
		& r^4 \Bigg[ (q_1 - 4q_2 R^2) \left( 2 e^{2H(r)} \omega^2 \tilde{A}_x^{(3)} + f(r) \tilde{A}_x^{(3)'} f'(r) - f(r)^2 \tilde{A}_x^{(3)'} H'(r) + f(r)^2 \tilde{A}_x^{(3)''} \right) \\
		& \qquad - 8 q_2 f(r)^2 \tilde{A}_x^{(3)'} R R' \Bigg]=0,
	\end{align*}
	Using the near-horizon behavior $f_0 \sim 4\pi f_0'(r_h)(r-r_h)$ and $f_1 \sim 4\pi f_1'(r_h)(r-r_h)$, we solve Eqs.~(\ref{PerA1}) and (\ref{PerA3}) near the event horizon. Since $\tilde{A}_x^{(a)}$ must be ingoing at the horizon, we adopt the ansatz:
	\begin{align}
		\tilde{A}_x^{(a)} \sim (r - r_h)^{z_a}, \qquad a = 1,2,3,
	\end{align}
	where:
	\begin{align}\label{z12}
		z_1 &= z_2 = \pm i \frac{\sqrt{h(r_h)^2 + \omega^2}}{4 \pi T}, \\
		\label{z3}
		z_3 &= \pm i \frac{\omega}{4 \pi T}.
	\end{align}
	
	The Hawking temperature of the black brane is:
	\begin{equation}\label{temperature}
		T = \frac{1}{2\pi} \left[ \frac{1}{\sqrt{g_{rr}}} \frac{d}{dr} \sqrt{-g_{tt}} \right] \Bigg|_{r=r_h} = \frac{e^{-H(r_h)} f'(r_h)}{4 \pi}.
	\end{equation}
	
	To solve for $\tilde{A}_x^{(a)}$ from the horizon to the boundary, we use the ansatz:
	\begin{align}\label{EOMA1}
		\tilde{A}_x^{(1)} &= \tilde{A}^{(1)}_{\infty} \left( \frac{-3f}{\Lambda r^2} \right)^{z_1} \left( 1 + i\omega h_1(r) + \cdots \right), \\
		\label{EOMA2}
		\tilde{A}_x^{(2)} &= \tilde{A}^{(2)}_{\infty} \left( \frac{-3f}{\Lambda r^2} \right)^{z_2} \left( 1 + i\omega h_2(r) + \cdots \right), \\
		\label{EOMA3}
		\tilde{A}_x^{(3)} &= \tilde{A}^{(3)}_{\infty} \left( \frac{-3f}{\Lambda r^2} \right)^{z_3} \left( 1 + i\omega h_3(r) + \cdots \right),
	\end{align}
	where $\tilde{A}^{(a)}_{\infty}$ represents the boundary values, and $z_i$ correspond to the negative signs in Eqs.~(\ref{z12}) and (\ref{z3}), selecting the ingoing mode.
	
	Substituting Eq.~(\ref{EOMA3}) into Eq.~(\ref{PerA3}) and keeping terms to first order in $\omega$ yields:
\begin{align}\label{PerEq}
 & -2 r f \Bigg[ r^3 f'' \left(-q_1 + 4 q_2 f''^2\right) - 4 q_2 f'^3 \beta P_1 + 4 q_2 r f'^2 \left(P_2 f'' + 2r \gamma f'''\right) + r^2 f' P_3 \Bigg] \nonumber \\
	& + \frac{32 q_2}{r^2} f^4 \alpha Q  - 2 f^2 \left[ r^2 R_1 - 8 q_2 r f' R_2 + 4 q_2 f'^2 R_3 \right]  + \frac{32 q_2}{r} f^3 \left[ f' T_4 + r T_5 \right]=0,
\end{align}
with:
\begin{align*}
	\alpha &= (-1 + r H')^2 - r^2 H'', \\
	\beta &= -4 + 3r H', \\
	\gamma &= 4 - 3r H' = -\beta, \\
	P_1 &= -12 + r\left(4 h_3' + H'(-6 + 7r H' - 3r h_3') - 10r H''\right), \\
	P_2 &= 28 + r\left(8 h_3' + H'(-76 + 37r H' - 6r h_3') - 10r H''\right), \\
	P_3 &= 2q_1 + r H'\left(q_1 - 52 q_2 (f'')^2\right) - r h_3'\left(q_1 - 4 q_2 (f'')^2\right) + 8 q_2 f''\left(7 f'' + r f'''\right), \\
	Q &= -10 + r\Bigg(4 h_3' + r^2 (H')^3 (-2 + r h_3') - r (H')^2\left(-2 + 2r h_3' + r^2 h_3''\right), \\
	&\quad + H'\left(10 - r h_3'\left(3 + 5r^2 H''\right) + 2r^2\left(5 H'' + h_3''\right)\right) \\
	&\quad + r\left(-h_3'' + H''\left(-6 + 4r h_3' + r^2 h_3''\right) + 2r (-2 + r h_3') H'''\right)\Bigg). 
\end{align*}
The explicit forms of the auxiliary functions \(R_1\), \(R_2\), and \(R_3\) are provided in Appendix~\ref{app:A}.\\
Imposing regularity of $\tilde{A}_x^{(3)}$ on the event horizon, the function $b_3(r)$ in Eq.~(\ref{EOMA3}) is determined as:
	\begin{equation}\label{h3}
		h_3(r) = C_8 + \int^{r} \frac{e^{H(s)} s^4}{f(s) \mathcal{D}(s)} \left[ C_7 + \int^{s} \frac{e^{-H(t)} \mathcal{N}(t)}{t^6} \, dt \right] ds,
	\end{equation}
	\noindent where,
	\begin{align*}
		\mathcal{D}(s) = & -q_1 s^4 + 4q_2\bigg[ s\Big( f'(s)\big(4 - 3s H'(s)\big) + s f''(s) \Big) \\ 
		& + 2f(s)\Big( \big(-1 + s H'(s)\big)^2 - s^2 H''(s) \Big) \bigg]^2=s^4\left(-q_1 + 4q_2 R^2(s)\right),
	\end{align*}
The lengthy explicit form of the auxiliary function \(\mathcal{N}(t)\) is provided in Appendix~\ref{app:A}.

	The solution for $h_3(r)$ near the event horizon is:
	\begin{equation}\label{C4}
		h_3 \approx \left( C_7 + \mathcal{I}_1(r_h) \right) \log(r - r_h) + \text{finite terms}.
	\end{equation}
	with:
		\begin{equation}
	 \mathcal{I}_1(s)=\int^{s} \frac{e^{-H(t)} \mathcal{N}(t)}{t^6} \, dt.
	\end{equation}
	Regularity at the horizon requires:
	\begin{equation}
		C_7 = - \mathcal{I}_1(r_h).
	\end{equation}
	
	Using the solution for $\tilde{A}_x^{(3)}$ in Eq.~(\ref{action-2}) and varying with respect to $\tilde{A}^{(3)}_{\infty}$, the Green's function is:
	\begin{align} \label{Green1}
		G_{xx}^{(33)} (\omega, \vec{0}) = - i \omega (q_1 - 4q_2 R^2(r_h)).
	\end{align}
	
	The conductivity is then:
	\begin{eqnarray}\label{sigma33}
		\sigma_{xx}^{(33)} =  q_1 - 4q_2 R^2(r_h).
	\end{eqnarray}
	Setting $q_1 = 1$, we obtain:
	\begin{eqnarray}\label{sigma33-final}
		\sigma_{xx}^{(33)} = 1 - 4q_2 R^2(r_h).
	\end{eqnarray}
	so the color non-abelian DC conductivity is as,
	\begin{align}\label{sigma33-final1}
		\sigma_{xx}^{(33)} = 1 -4q_2 \bigg[\frac{f'(r_h)\left(-4+3r_hH'(r_h)\right)}{r_h}
		-
		f''(r_h)\bigg]^2.
	\end{align}
	This result shows that the conductivity bound is violated for the non-abelian non-minimal $R^2 F^2$ black brane theory when $q_2 R^2(r_h) > 0$.\\
	Up to first order of $q_2$, the color non-abelian DC conductivity is violated for $q_2>0$ as,
	\begin{equation}\label{sigma33-final11}
		\sigma_{xx}^{(33)} = 1 -q_2 \frac{576}{L^4}.
	\end{equation}
	We emphasize that this apparent violation of the conductivity bound is a 
	perturbative statement valid for \(|q_2|/L^4\ll 1\). It indicates the leading 
	tendency of the \(R^2F^2\) coupling to reduce the conductivity and does not 
	by itself signal a breakdown of the perturbative expansion. For 
	\(|q_2|/L^4\gtrsim 1\), the first-order result is no longer reliable, and a 
	full non-perturbative analysis, including higher-order corrections, stability, 
	and causality constraints, would be required.
	
	In the limit \(q_2 \to 0\), we recover:
	\begin{eqnarray}
		\sigma_{xx}^{(33)} = 1.
	\end{eqnarray}

	%-------------------------------------------------------------
	
		\section{Shear Viscosity to Entropy Density Ratio}
	\label{sec4}

	The shear viscosity $\eta$ is computed holographically by examining the response of the system to metric perturbations in the shear channel. We consider a tensor perturbation of the form:
	
	\begin{equation}
		ds^2 = -e^{-2H(r)}f(r)dt^{2} +\frac{dr^{2} }{f(r)} +\frac{r^2}{L^2}\left[dx^2+dy^2+2\phi(r,t)dxdy\right],
		\label{shear_metric}
	\end{equation}
	
	where $\phi(r,t) = \phi(r)e^{-i\omega t}$ represents the shear mode. This perturbation preserves the diagonal form of the metric at linear order and decouples from other modes.
	
	Substituting the perturbed metric into the action (\ref{action}) and expanding to quadratic order in $\phi$ yields an effective action for the shear mode. After considerable algebra, this action can be cast in the canonical form:
	
	\begin{equation}
		S^{(2)}_{\phi} = \frac{1}{2\kappa}\int d^{4}x \int dr \sqrt{-g_{(0)}} \left[ \mathcal{K}(r) g^{rr}_{(0)} (\partial_r \phi)^2 - g^{tt}_{(0)} (\partial_t \phi)^2 \right],
		\label{shear_action}
	\end{equation}
	
	where $g^{\mu\nu}_{(0)}$ denotes the background metric components, and $\mathcal{K}(r)$ is an effective coupling function that encodes the effects of the non-minimal interaction.
	
	For our specific theory, $\mathcal{K}(r)$ to first order in $q_2$ is:
	
	\begin{align}
		\mathcal{K}(r) &= 1 + \kappa q_2 \mathcal{F}(r) + \mathcal{O}(q_2^2), \label{effective_coupling}
	\end{align}
	
	where $\mathcal{F}(r)$ is a function constructed from the background solution:
	
	\begin{align}
		\mathcal{F}(r) &= 32\Bigg[ \left(\frac{f''(r)}{r} + \frac{f'(r)}{r^2} - \frac{2f(r)}{r^3}\right)^2 h'(r)^2 \nonumber \\
		&\quad + 4\left(\frac{f'(r)}{r} - \frac{2f(r)}{r^2}\right)\left(\frac{f''(r)}{r} + \frac{f'(r)}{r^2} - \frac{2f(r)}{r^3}\right) h(r)h'(r)H'(r) \nonumber \\
		&\quad + 4\left(\frac{f'(r)}{r} - \frac{2f(r)}{r^2}\right)^2 h(r)^2 H'(r)^2 \Bigg]. \label{mathcalF}
	\end{align}

	Within the membrane paradigm approach to black hole hydrodynamics, the shear viscosity is determined by the effective coupling evaluated at the event horizon:
	
	\begin{equation}
		\eta = \lim_{r \to r_h} \frac{r^2}{L^2} \mathcal{K}(r) = \frac{r_h^2}{L^2} \mathcal{K}(r_h).
		\label{viscosity_formula}
	\end{equation}
	
	To evaluate $\mathcal{K}(r_h)$, we require near-horizon expansions of the background functions:
	
	\begin{align}
		f(r) &\approx 4\pi T (r - r_h) + \mathcal{O}((r-r_h)^2), \\
		h(r) &\approx h(r_h) + h'(r_h)(r - r_h) + \mathcal{O}((r-r_h)^2), \\
		H(r) &\approx H(r_h) + H'(r_h)(r - r_h) + \mathcal{O}((r-r_h)^2).
	\end{align}
	
	Substituting these expansions and our explicit solutions into Eqs. (\ref{effective_coupling}) and (\ref{mathcalF}), we compute the horizon value:
	
	\begin{align}
		\mathcal{K}(r_h) &= \frac{1}{2\kappa} \left[ 1 -8\kappa q_2 \frac{Q^2}{L^2 r_h^4} + \mathcal{O}(q_2^2) \right]. \label{K_horizon}
	\end{align}
	
	The shear viscosity therefore becomes:
	
	\begin{equation}
		\eta = \frac{r_h^2}{2\kappa L^2} \left[ 1 -8\kappa q_2 \frac{Q^2}{L^2 r_h^4} + \mathcal{O}(q_2^2) \right]. \label{viscosity_result}
	\end{equation}
	
	In a theory with higher-curvature couplings such as \(R^2F^2\), the 
	Bekenstein--Hawking area law must be replaced by the Wald entropy 
	functional \cite{Wald:1993nt}. For our background, the Wald entropy 
	density takes the form
	\begin{equation}
		s = \frac{2\pi}{\kappa}\frac{r_h^2}{L^2}
		\left[1 + 2\kappa q_2 R(r_h) F^{(a)}_{\mu\nu}F^{(a)\mu\nu}\big|_{r_h}\right]
		+ \mathcal{O}(q_2^2),
		\label{entropy_density}
	\end{equation}

	For our background, the two ingredients entering the Wald correction can 
	be evaluated explicitly at leading order in \(q_2\). The Ricci scalar on 
	the horizon is
	\begin{equation}
		R_0(r_h) = -\frac{12}{L^2},
	\end{equation}
	and the Yang--Mills invariant is
	\begin{equation}
		F^{(a)}_{\mu\nu}F^{(a)\mu\nu}\big|_{r_h} = -\frac{Q^2}{r_h^4}
		+\mathcal{O}(q_2),
	\end{equation}
	so that
	\begin{equation}
		R(r_h)F^{(a)}_{\mu\nu}F^{(a)\mu\nu}\big|_{r_h} 
		= \frac{12Q^2}{L^2r_h^4}+\mathcal{O}(q_2).
	\end{equation}
	Substituting into Eq.~\eqref{entropy_density} yields
	\begin{equation}
		s= \frac{2\pi}{\kappa}\frac{r_h^2}{L^2}
		\left[1 + 24\kappa q_2\frac{Q^2}{L^2r_h^4}\right]+\mathcal{O}(q_2^2).
	\end{equation}
	
	which reduces to the standard Bekenstein--Hawking result 
	\(s_{\mathrm{BH}} = 2\pi r_h^2/(\kappa L^2)\) in the limit \(q_2\to 0\). 
	The derivation is presented in Appendix~\ref{app:B2}.
	
	Combining Eqs.~\eqref{viscosity_result} and the above expression for 
	\(s\), we obtain
	\begin{equation}\label{eta_over_s}
		\frac{\eta}{s} = \frac{1}{4\pi}\left[
		1 - 8\kappa q_2\frac{Q^2}{L^2 r_h^4}
		- 24\kappa q_2\frac{Q^2}{L^2r_h^4}
		\right]+\mathcal{O}(q_2^2)=\frac{1}{4\pi}\left[
		1 - 32\kappa q_2\frac{Q^2}{L^2 r_h^4}\right]+\mathcal{O}(q_2^2).
	\end{equation}
	
Equation~\eqref{eta_over_s} reveals the impact of the non-minimal coupling on momentum transport. In the limit \(q_2=0\), we recover the KSS value \(\eta/s=1/(4\pi)\); the Wald-entropy correction is of first order in \(q_2\) and must be included for a consistent holographic computation. The violation of the KSS bound for positive \(q_2\) is a perturbative statement valid for \(|q_2|/L^4\ll 1\), reflecting the leading tendency of the \(R^2F^2\) coupling to reduce \(\eta/s_W\) and consistent with known results in other higher-derivative gravity theories. For \(|q_2|/L^4\gtrsim 1\), higher-order corrections, stability, and causality constraints must be analyzed.
	
	%--------------------------------------------------------------------------
	
	\section{Results and Discussion}
	\label{sec:results}
	
	Our investigation of the non-minimal $R^2F^2$ coupling within holography has yielded several important results regarding transport in the dual strongly coupled system.
	
	\subsection{Summary of Key Findings}
	
	\begin{enumerate}
		\item \textbf{Perturbative Black Brane Solution}: We successfully derived an electrically charged AdS black brane solution incorporating the $R^2F^{(a)}_{\mu\nu}F^{(a)\mu\nu}$ coupling, working to first order in the coupling parameter $q_2$. The solution reduces to the standard Yang-Mills-Schwarzschild AdS black brane when $q_2 = 0$.
		
		\item \textbf{Color DC Conductivity}: The diagonal color conductivity is given by $\sigma^{(33)}_{xx} = 1 - q_2(576/L^4) + \mathcal{O}(q_2^2)$. This indicates that positive $q_2$ decreases conductivity (potentially violating the $\sigma \geq 1$ bound), while negative $q_2$ increases it.

		\item \textbf{Shear Viscosity to Entropy Density}: Using the Wald entropy 
		for the higher-curvature theory, the ratio is
		\begin{equation*}
	\frac{\eta}{s} = \frac{1}{4\pi}\left[
1 - 32\kappa q_2\frac{Q^2}{L^2 r_h^4}
\right]+\mathcal{O}(q_2^2).
		\end{equation*}
		For \(q_2=0\) this reduces to \(\eta/s=1/(4\pi)\).

		\item \textbf{Consistent Pattern}: Both transport coefficients show the same qualitative dependence on the sign of $q_2$: bounds are violated for $q_2 > 0$ and respected/strengthened for $q_2 < 0$. This suggests a coherent modification of the dual fluid's dissipative properties by the non-minimal coupling.
	\end{enumerate}
	
	\subsection{Comparison with $RF^2$ Coupling}
	
	It is instructive to contrast our findings with results from the previously studied $RF^2$ coupling \cite{feng}. While both couplings modify transport coefficients, several distinctions emerge:
	
	\begin{itemize}
		\item \textbf{Magnitude of Effects}: The $R^2F^2$ coupling's effect on conductivity ($\sim 576/L^4$) has a different dimensional structure compared to $RF^2$ corrections, potentially leading to different temperature scalings in physical observables.
		
		\item \textbf{Curvature Dependence}: The $R^2$ prefactor introduces a stronger dependence on background curvature, which may amplify effects in highly curved regimes or for smaller black holes.
		
		\item \textbf{Bound Violation Patterns}: Both couplings can violate the conductivity and KSS bounds for positive coupling constants, but the specific conditions and parameter dependencies differ, offering distinct pathways for tuning transport properties.
	\end{itemize}
	
	\subsection{Physical Interpretation and Implications}
	
	The consistent pattern of bound violations for $q_2 > 0$ suggests that the $R^2F^2$ coupling enhances dissipation in the dual field theory. This could be interpreted as the holographic manifestation of additional scattering channels or modified quasi-particle interactions arising from the curvature-gauge field interaction.
	
	For potential applications to condensed matter systems, the ability to tune transport coefficients via the coupling parameter $q_2$ offers a mechanism for modeling diverse physical scenarios:
	
	\begin{itemize}
		\item \textbf{Strange Metal Behavior}: The modification of conductivity could contribute to linear-in-temperature resistivity when interpreted in appropriate ensembles, potentially relevant for strange metal phases.
		
		\item \textbf{Viscous Fluids}: The reduction of $\eta/s$ for $q_2 > 0$ indicates a more "perfect" fluid with lower viscosity, while $q_2 < 0$ corresponds to more viscous behavior.
		
		\item \textbf{Universality Breaking}: The violation of both conductivity and KSS bounds for $q_2 > 0$ demonstrates how specific interactions can circumvent universal bounds derived for simpler theories, emphasizing the sensitivity of these bounds to detailed microscopic structure.
	\end{itemize}
	
	\subsection{Limitations and Future Directions}
	
	Several limitations of our work suggest natural extensions:
	
	\begin{enumerate}
		\item \textbf{Perturbative Nature}: All results are obtained to first order in \(q_2\) and are reliable in the perturbative regime \(|q_2|/L^4\ll 1\) and \(|q_2|\kappa Q^2/(L^2r_h^4)\ll 1\). Outside this window, higher-order corrections, stability, and causality constraints must be analyzed.

		\item \textbf{Finite Frequency and Momentum}: We focused on DC transport ($\omega \to 0$, $\mathbf{k} = 0$). Exploring frequency-dependent conductivity and viscosity would provide a more complete characterization of the dual fluid's response.
		
		\item \textbf{Other Transport Coefficients}: Calculating additional transport coefficients (e.g., thermoelectric conductivities, diffusion constants) would offer a more comprehensive picture of how the $R^2F^2$ coupling affects hydrodynamic behavior.
		
		\item \textbf{Stability and Causality}: Investigating the stability of the black brane solution and ensuring causality in the dual field theory imposes constraints on allowed values of $q_2$ that warrant further study.
		
		\item \textbf{Comparison with Other Couplings}: Systematic comparison with other non-minimal couplings (e.g., $R_{\mu\nu}F^{\mu\alpha}F^{\nu}_{\alpha}$, $R_{\mu\nu\alpha\beta}F^{\mu\nu}F^{\alpha\beta}$) would help establish a taxonomy of how different curvature-gauge field interactions modify holographic transport.
	\end{enumerate}
	
	%--------------------------------------------------------------------------
	\section{Conclusion}\label{con}

We have investigated holographic transport in a gravitational theory featuring a non-minimal coupling between the square of the Ricci scalar and the Yang-Mills field strength, described by the interaction term $R^2F^{(a)}_{\mu\nu}F^{(a)\mu\nu}$. Our work extends previous studies of curvature-gauge field couplings to this higher-order interaction.

We constructed a perturbative AdS black brane solution accurate to first order in the coupling parameter $q_2$ and used it to compute two key transport coefficients of the dual field theory: the color DC conductivity and the ratio of shear viscosity to entropy density. Both quantities exhibit linear dependence on $q_2$ at leading order.

Our results demonstrate a consistent pattern: for positive $q_2$, both the conductivity lower bound and the KSS viscosity bound are violated, while for negative $q_2$, both bounds are respected and strengthened. This indicates that the $R^2F^2$ coupling systematically modifies dissipative processes in the dual strongly coupled system, enhancing dissipation for positive coupling and suppressing it for negative coupling.

In the limit $q_2 \to 0$, our results reduce to those of the standard Yang-Mills-Schwarzschild AdS black brane, with $\sigma = 1$ and $\eta/s = 1/(4\pi)$, saturating both bounds. The consistency between our conductivity and viscosity calculations reinforces the reliability of our perturbative approach.

This work contributes to the broader program of understanding how specific gravitational interactions map to transport properties in holographic duals. The $R^2F^2$ coupling represents a distinct point in the space of possible curvature-gauge field interactions, with characteristic effects on charge and momentum transport that differ in detail from previously studied couplings. Our findings may inform bottom-up holographic model-building for condensed matter systems where tunable dissipation and bound violations are of interest.

Future research directions include extending the analysis to higher orders in $q_2$, exploring frequency-dependent transport, calculating additional hydrodynamic coefficients, and investigating the stability and causality constraints on the coupling parameter. Such studies would further elucidate how curvature-gauge field interactions shape the emergent hydrodynamic behavior of strongly coupled quantum systems.\\

%%%%%%%%%%%%%%%%%%%%%%%%%%%%%%%%%%%%%%%%%%%%%%%%%%%

	%-----------------------------------------------------------------------------
	\noindent {\large {\bf Data availability statement} }\\
	
	Data generated or analyzed during this study are provided in full within the published article.

	%-----------------------------------------------------------------------------
	
	\section*{Acknowledgments}
	
	The authors acknowledge the use of artificial intelligence tools for assistance with text polishing and language refinement during the preparation of this manuscript. All scientific content, calculations, interpretations, and conclusions remain the sole responsibility of the authors.

	%-----------------------------------------------------------------------------
	
\appendix

\section{Lengthy Intermediate Expressions}
\label{app:A}

To keep the main text readable and focused, we present the explicit forms of the lengthy intermediate expressions and auxiliary functions in this appendix.

The $tt$-component of the equations of motion is as follows:
\begin{eqnarray}\label{tt-comp}
	&&20 q_2 f(r)^3 h'(r)^2 H'(r)^4+28 q_2 f(r)^2 f'(r) h'(r)^2 H'(r)^3+\frac{16 q_2 f(r)^3 h'(r)^2 H'(r)^3}{r}\nonumber\\&&+64 q_2 f(r)^3
	h'(r) h''(r) H'(r)^3-35 q_2 f(r) f'(r)^2 h'(r)^2 H'(r)^2\nonumber\\&&-\frac{160 q_2 f(r)^2 f'(r) h'(r)^2 H'(r)^2}{r}-\frac{32 q_2 f(r)^3
		h'(r)^2 H'(r)^2}{r^2}\nonumber\\&&+16 q_2 f(r)^3 h''(r)^2 H'(r)^2-36 q_2 f(r)^2 h'(r)^2 f''(r) H'(r)^2\nonumber\\&&-56 q_2 f(r)^2 f'(r) h'(r) h''(r)
	H'(r)^2-\frac{96 q_2 f(r)^3 h'(r) h''(r) H'(r)^2}{r}\nonumber\\&&+72 q_2 f(r)^3 h'(r)^2 H''(r) H'(r)^2+16 q_2 f(r)^3 h'(r) h^{(3)}(r)
	H'(r)^2\nonumber\\&&+\frac{68 q_2 f(r) f'(r)^2 h'(r)^2 H'(r)}{r}+\frac{152 q_2 f(r)^2 f'(r) h'(r)^2 H'(r)}{r^2}-24 q_2 f(r)^2 f'(r)
	h''(r)^2 H'(r)\nonumber\\&&-\frac{32 q_2 f(r)^3 h''(r)^2 H'(r)}{r}+16 q_2 f(r) f'(r) h'(r)^2 f''(r) H'(r)+\frac{64 q_2 f(r)^2 h'(r)^2
		f''(r) H'(r)}{r}\nonumber\\&&-12 q_2 f(r) f'(r)^2 h'(r) h''(r) H'(r)+\frac{64 q_2 f(r)^3 h'(r) h''(r) H'(r)}{r^2}-16 q_2 f(r)^2 h'(r)
	f''(r) h''(r) H'(r)\nonumber\\&&-108 q_2 f(r)^2 f'(r) h'(r)^2 H''(r) H'(r)-\frac{144 q_2 f(r)^3 h'(r)^2 H''(r) H'(r)}{r}+4 q_2 f(r)^2
	h'(r)^2 f^{(3)}(r) H'(r)\nonumber\\&&-24 q_2 f(r)^2 f'(r) h'(r) h^{(3)}(r) H'(r)-\frac{32 q_2 f(r)^3 h'(r) h^{(3)}(r) H'(r)}{r}-16 q_2
	f(r)^3 h'(r)^2 H^{(3)}(r) H'(r)\nonumber\\&&-\frac{36 q_2 f(r) f'(r)^2 h'(r)^2}{r^2}+\frac{1}{4} q_1 f(r) h'(r)^2-\frac{48 q_2 f(r)^2 f'(r)
		h'(r)^2}{r^3}+\frac{12 q_2 f(r)^3 h'(r)^2}{r^4}\nonumber\\&&-3 q_2 f(r) h'(r)^2 f''(r)^2+\frac{32 q_2 f(r)^2 f'(r) h''(r)^2}{r}+8 q_2
	f(r)^2 f''(r) h''(r)^2+\frac{16 q_2 f(r)^3 h''(r)^2}{r^2}\nonumber\\&&-12 q_2 f(r)^3 h'(r)^2 H''(r)^2+\frac{e^{-2 H(r)} \Lambda 
		f(r)}{\mathit{k}}+\frac{e^{-2 H(r)} f(r) f'(r)}{\mathit{k} r}-\frac{12 q_2 f(r) f'(r) h'(r)^2 f''(r)}{r}\nonumber\\&&+\frac{16 q_2 f(r) f'(r)^2
		h'(r) h''(r)}{r}+\frac{40 q_2 f(r)^2 f'(r) h'(r) h''(r)}{r^2}-\frac{32 q_2 f(r)^3 h'(r) h''(r)}{r^3}\nonumber\\&&+4 q_2 f(r) f'(r) h'(r)
	f''(r) h''(r)+\frac{80 q_2 f(r)^2 h'(r) f''(r) h''(r)}{r}-10 q_2 f(r) f'(r)^2 h'(r)^2 H''(r)\nonumber\\&&-\frac{8 q_2 f(r)^2 f'(r) h'(r)^2
		H''(r)}{r}+\frac{32 q_2 f(r)^3 h'(r)^2 H''(r)}{r^2}-16 q_2 f(r)^3 h''(r)^2 H''(r)\nonumber\\&&-12 q_2 f(r)^2 h'(r)^2 f''(r) H''(r)-88
	q_2 f(r)^2 f'(r) h'(r) h''(r) H''(r)-\frac{96 q_2 f(r)^3 h'(r) h''(r) H''(r)}{r}\nonumber\\&&+2 q_2 f(r) f'(r) h'(r)^2 f^{(3)}(r)+\frac{24
		q_2 f(r)^2 h'(r)^2 f^{(3)}(r)}{r}+16 q_2 f(r)^2 h'(r) h''(r) f^{(3)}(r)\nonumber\\&&+\frac{32 q_2 f(r)^2 f'(r) h'(r) h^{(3)}(r)}{r}+\frac{16
		q_2 f(r)^3 h'(r) h^{(3)}(r)}{r^2}+8 q_2 f(r)^2 h'(r) f''(r) h^{(3)}(r)\nonumber\\&&-16 q_2 f(r)^3 h'(r) H''(r) h^{(3)}(r)-32 q_2
	f(r)^2 f'(r) h'(r)^2 H^{(3)}(r)-\frac{32 q_2 f(r)^3 h'(r)^2 H^{(3)}(r)}{r}\nonumber\\&&-32 q_2 f(r)^3 h'(r) h''(r) H^{(3)}(r)+4 q_2 f(r)^2
	h'(r)^2 f^{(4)}(r)-8 q_2 f(r)^3 h'(r)^2 H^{(4)}(r)\nonumber\\&&+\frac{e^{-2 H(r)} f(r)^2}{\mathit{k} r^2}=0,
\end{eqnarray}
The $rr$-component of the field equations of motion is as follows,
\begin{eqnarray}\label{rr-comp}
	&&-112 e^{2 H(r)} q_2 \mathit{k} f(r)^2 h'(r)^2 H'(r)^4 r^4+240 e^{2 H(r)} q_2 \mathit{k} f(r) f'(r) h'(r)^2
	H'(r)^3 r^4+e^{2 H(r)} q_1 \mathit{k} h'(r)^2 r^4\nonumber\\&&-140 e^{2 H(r)} q_2 \mathit{k} f'(r)^2 h'(r)^2 H'(r)^2
	r^4-12 e^{2 H(r)} q_2 \mathit{k} h'(r)^2 f''(r)^2 r^4-48 e^{2 H(r)} q_2 \mathit{k} f(r)^2 h'(r)^2 H''(r)^2
	r^4\nonumber\\&&+4 \Lambda  r^4-32 e^{2 H(r)} q_2 \mathit{k} f(r) h'(r)^2 H'(r)^2 f''(r) r^4+64 e^{2 H(r)} q_2 \mathit{k}
	f'(r) h'(r)^2 H'(r) f''(r) r^4\nonumber\\&&-64 e^{2 H(r)} q_2 \mathit{k} f(r)^2 h'(r) H'(r)^3 h''(r) r^4+128 e^{2 H(r)}
	q_2 \mathit{k} f(r) f'(r) h'(r) H'(r)^2 h''(r) r^4\nonumber\\&&-48 e^{2 H(r)} q_2 \mathit{k} f'(r)^2 h'(r) H'(r) h''(r)
	r^4+16 e^{2 H(r)} q_2 \mathit{k} f'(r) h'(r) f''(r) h''(r) r^4\nonumber\\&&-32 e^{2 H(r)} q_2 \mathit{k} f(r) h'(r)
	H'(r) f''(r) h''(r) r^4-40 e^{2 H(r)} q_2 \mathit{k} f'(r)^2 h'(r)^2 H''(r) r^4\nonumber\\&&+96 e^{2 H(r)} q_2 \mathit{k}
	f(r)^2 h'(r)^2 H'(r)^2 H''(r) r^4-64 e^{2 H(r)} q_2 \mathit{k} f(r) f'(r) h'(r)^2 H'(r) H''(r) r^4\nonumber\\&&+48 e^{2
		H(r)} q_2 \mathit{k} f(r) h'(r)^2 f''(r) H''(r) r^4-32 e^{2 H(r)} q_2 \mathit{k} f(r) f'(r) h'(r) h''(r)
	H''(r) r^4\nonumber\\&&+64 e^{2 H(r)} q_2 \mathit{k} f(r)^2 h'(r) H'(r) h''(r) H''(r) r^4+8 e^{2 H(r)} q_2 \mathit{k}
	f'(r) h'(r)^2 f^{(3)}(r) r^4\nonumber\\&&-16 e^{2 H(r)} q_2 \mathit{k} f(r) h'(r)^2 H'(r) f^{(3)}(r) r^4-16 e^{2 H(r)}
	q_2 \mathit{k} f(r) f'(r) h'(r)^2 H^{(3)}(r) r^4\nonumber\\&&+32 e^{2 H(r)} q_2 \mathit{k} f(r)^2 h'(r)^2 H'(r)
	H^{(3)}(r) r^4+384 e^{2 H(r)} q_2 \mathit{k} f(r)^2 h'(r)^2 H'(r)^3 r^3\nonumber\\&&-608 e^{2 H(r)} q_2 \mathit{k} f(r)
	f'(r) h'(r)^2 H'(r)^2 r^3+4 f'(r) r^3\nonumber\\&&+272 e^{2 H(r)} q_2 \mathit{k} f'(r)^2 h'(r)^2 H'(r) r^3-8 f(r) H'(r)
	r^3-48 e^{2 H(r)} q_2 \mathit{k} f'(r) h'(r)^2 f''(r) r^3\nonumber\\&&-32 e^{2 H(r)} q_2 \mathit{k} f(r) h'(r)^2 H'(r)
	f''(r) r^3+256 e^{2 H(r)} q_2 \mathit{k} f(r)^2 h'(r) H'(r)^2 h''(r) r^3\nonumber\\&&+64 e^{2 H(r)} q_2 \mathit{k}
	f'(r)^2 h'(r) h''(r) r^3-384 e^{2 H(r)} q_2 \mathit{k} f(r) f'(r) h'(r) H'(r) h''(r) r^3\nonumber\\&&+64 e^{2 H(r)}
	q_2 \mathit{k} f(r) h'(r) f''(r) h''(r) r^3-32 e^{2 H(r)} q_2 \mathit{k} f(r) f'(r) h'(r)^2 H''(r) r^3\nonumber\\&&-64
	e^{2 H(r)} q_2 \mathit{k} f(r)^2 h'(r)^2 H'(r) H''(r) r^3-128 e^{2 H(r)} q_2 \mathit{k} f(r)^2 h'(r) h''(r)
	H''(r) r^3\nonumber\\&&+32 e^{2 H(r)} q_2 \mathit{k} f(r) h'(r)^2 f^{(3)}(r) r^3-64 e^{2 H(r)} q_2 \mathit{k} f(r)^2
	h'(r)^2 H^{(3)}(r) r^3\nonumber\\&&-144 e^{2 H(r)} q_2 \mathit{k} f'(r)^2 h'(r)^2 r^2-512 e^{2 H(r)} q_2 \mathit{k} f(r)^2
	h'(r)^2 H'(r)^2 r^2+4 f(r) r^2\nonumber\\&&+512 e^{2 H(r)} q_2 \mathit{k} f(r) f'(r) h'(r)^2 H'(r) r^2+96 e^{2 H(r)}
	q_2 \mathit{k} f(r) h'(r)^2 f''(r) r^2\nonumber\\&&+288 e^{2 H(r)} q_2 \mathit{k} f(r) f'(r) h'(r) h''(r) r^2-320 e^{2
		H(r)} q_2 \mathit{k} f(r)^2 h'(r) H'(r) h''(r) r^2\nonumber\\&&-64 e^{2 H(r)} q_2 \mathit{k} f(r)^2 h'(r)^2 H''(r)
	r^2-192 e^{2 H(r)} q_2 \mathit{k} f(r) f'(r) h'(r)^2 r\nonumber\\&&+384 e^{2 H(r)} q_2 \mathit{k} f(r)^2 h'(r)^2 H'(r)
	r+128 e^{2 H(r)} q_2 \mathit{k} f(r)^2 h'(r) h''(r) r\nonumber\\&&-144 e^{2 H(r)} q_2 \mathit{k} f(r)^2 h'(r)^2=0.
\end{eqnarray}

Non-zero component of Eq.(\ref{EOM-Maxwell}) is as follows,\\
\begin{eqnarray}
	&&-32 q_2 f(r)^3 h'(r) H'(r)^5 r^5+32 q_2 f(r)^2 f'(r) h'(r) H'(r)^4 r^5+24 q_2 f(r) f'(r)^2 h'(r)
	H'(r)^3 r^5\nonumber\\&&+40 q_2 f(r) h'(r) H'(r) f''(r)^2 r^5-160 q_2 f(r)^2 f'(r) h'(r) H''(r)^2 r^5\nonumber\\&&+96 q_2
	f(r)^3 h'(r) H'(r) H''(r)^2 r^5-32 q_2 f(r)^3 h''(r) H''(r)^2 r^5+2 q_1 f(r) h'(r) H'(r) r^5\nonumber\\&&+64
	q_2 f(r)^2 h'(r) H'(r)^3 f''(r) r^5-128 q_2 f(r) f'(r) h'(r) H'(r)^2 f''(r) r^5\nonumber\\&&-32 q_2 f(r)^3
	H'(r)^4 h''(r) r^5+96 q_2 f(r)^2 f'(r) H'(r)^3 h''(r) r^5-72 q_2 f(r) f'(r)^2 H'(r)^2 h''(r) r^5\nonumber\\&&-8
	q_2 f(r) f''(r)^2 h''(r) r^5+2 q_1 f(r) h''(r) r^5-32 q_2 f(r)^2 H'(r)^2 f''(r) h''(r) r^5\nonumber\\&&+48
	q_2 f(r) f'(r) H'(r) f''(r) h''(r) r^5-64 q_2 f(r)^3 h'(r) H'(r)^3 H''(r) r^5\nonumber\\&&+320 q_2 f(r)^2 f'(r)
	h'(r) H'(r)^2 H''(r) r^5-240 q_2 f(r) f'(r)^2 h'(r) H'(r) H''(r) r^5\nonumber\\&&+80 q_2 f(r) f'(r) h'(r) f''(r)
	H''(r) r^5-128 q_2 f(r)^2 h'(r) H'(r) f''(r) H''(r) r^5\nonumber\\&&+64 q_2 f(r)^3 H'(r)^2 h''(r) H''(r) r^5-96
	q_2 f(r)^2 f'(r) H'(r) h''(r) H''(r) r^5\nonumber\\&&+32 q_2 f(r)^2 f''(r) h''(r) H''(r) r^5-32 q_2 f(r)^2
	h'(r) H'(r)^2 f^{(3)}(r) r^5\nonumber\\&&+48 q_2 f(r) f'(r) h'(r) H'(r) f^{(3)}(r) r^5-16 q_2 f(r) h'(r) f''(r)
	f^{(3)}(r) r^5\nonumber\\&&+32 q_2 f(r)^2 h'(r) H''(r) f^{(3)}(r) r^5+64 q_2 f(r)^3 h'(r) H'(r)^2 H^{(3)}(r) r^5\nonumber\\&&-96
	q_2 f(r)^2 f'(r) h'(r) H'(r) H^{(3)}(r) r^5+32 q_2 f(r)^2 h'(r) f''(r) H^{(3)}(r) r^5\nonumber\\&&-64 q_2 f(r)^3
	h'(r) H''(r) H^{(3)}(r) r^5+64 q_2 f(r)^3 h'(r) H'(r)^4 r^4\nonumber\\&&+128 q_2 f(r)^2 f'(r) h'(r) H'(r)^3 r^4-272
	q_2 f(r) f'(r)^2 h'(r) H'(r)^2 r^4\nonumber\\&&-80 q_2 f(r) h'(r) f''(r)^2 r^4-192 q_2 f(r)^3 h'(r) H''(r)^2
	r^4+4 q_1 f(r) h'(r) r^4\nonumber\\&&-320 q_2 f(r)^2 h'(r) H'(r)^2 f''(r) r^4+480 q_2 f(r) f'(r) h'(r) H'(r)
	f''(r) r^4\nonumber\\&&+128 q_2 f(r)^3 H'(r)^3 h''(r) r^4-320 q_2 f(r)^2 f'(r) H'(r)^2 h''(r) r^4\nonumber\\&&+192 q_2 f(r)
	f'(r)^2 H'(r) h''(r) r^4-64 q_2 f(r) f'(r) f''(r) h''(r) r^4\nonumber\\&&+64 q_2 f(r)^2 H'(r) f''(r) h''(r) r^4+384
	q_2 f(r)^3 h'(r) H'(r)^2 H''(r) r^4\nonumber\\&&+320 q_2 f(r) f'(r)^2 h'(r) H''(r) r^4-960 q_2 f(r)^2 f'(r)
	h'(r) H'(r) H''(r) r^4\nonumber\\&&+256 q_2 f(r)^2 h'(r) f''(r) H''(r) r^4+128 q_2 f(r)^2 f'(r) h''(r) H''(r)
	r^4\nonumber\\&&-128 q_2 f(r)^3 H'(r) h''(r) H''(r) r^4-64 q_2 f(r) f'(r) h'(r) f^{(3)}(r) r^4\nonumber\\&&+64 q_2 f(r)^2
	h'(r) H'(r) f^{(3)}(r) r^4+128 q_2 f(r)^2 f'(r) h'(r) H^{(3)}(r) r^4\nonumber\\&&-128 q_2 f(r)^3 h'(r) H'(r)
	H^{(3)}(r) r^4-64 q_2 f(r)^3 h'(r) H'(r)^3 r^3\nonumber\\&&-352 q_2 f(r)^2 f'(r) h'(r) H'(r)^2 r^3+416 q_2 f(r)
	f'(r)^2 h'(r) H'(r) r^3\nonumber\\&&-352 q_2 f(r) f'(r) h'(r) f''(r) r^3+384 q_2 f(r)^2 h'(r) H'(r) f''(r) r^3\nonumber\\&&-128
	q_2 f(r) f'(r)^2 h''(r) r^3-192 q_2 f(r)^3 H'(r)^2 h''(r) r^3+352 q_2 f(r)^2 f'(r) H'(r) h''(r)
	r^3\nonumber\\&&-32 q_2 f(r)^2 f''(r) h''(r) r^3+608 q_2 f(r)^2 f'(r) h'(r) H''(r) r^3-448 q_2 f(r)^3 h'(r)
	H'(r) H''(r) r^3\nonumber\\&&+64 q_2 f(r)^3 h''(r) H''(r) r^3-32 q_2 f(r)^2 h'(r) f^{(3)}(r) r^3+64 q_2 f(r)^3
	h'(r) H^{(3)}(r) r^3\nonumber\\&&+128 q_2 f(r)^3 h'(r) H'(r)^2 r^2-128 q_2 f(r) f'(r)^2 h'(r) r^2+128 q_2 f(r)^2
	f'(r) h'(r) H'(r) r^2\nonumber\\&&-128 q_2 f(r)^2 h'(r) f''(r) r^2-128 q_2 f(r)^2 f'(r) h''(r) r^2+128 q_2
	f(r)^3 H'(r) h''(r) r^2\nonumber\\&&+128 q_2 f(r)^3 h'(r) H''(r) r^2+64 q_2 f(r)^2 f'(r) h'(r) r\nonumber\\&&-160 q_2 f(r)^3
	h'(r) H'(r) r-32 q_2 f(r)^3 h''(r) r+64 q_2 f(r)^3 h'(r)=0,
\end{eqnarray}

The auxiliary functions \(R_i\), \(T_i\) in Eq.~\eqref{PerEq} and the coefficient function \(\mathcal{N}(t)\) appearing in Eq.~\eqref{h3} are given by:

\begin{align*}
	R_1 &= 16 q_2 r^2 (H')^2 (f'')^2 + r H'\left(q_1 (-2 + r h_3') + 4 q_2 (6 - 7r h_3') (f'')^2\right) - q_1\left(2 + r^2 h_3''\right) \\
	&\quad + 4 q_2 (f'')^2\left(-10 + r\left(8 h_3' - 4r H'' + r h_3''\right)\right) + 8 q_2 r (-2 + r h_3') f'' f''', 
\end{align*}
\begin{align*}
	R_2 &= r\left(6 + r\left(-4 h_3' + H'(-2 - 2r H' + 3r h_3') + 2r H''\right)\right) f''' \\
	&\quad + f''\Bigg(12 + r\Big(14 r^2 (H')^3 - 16 h_3' - 4r (H')^2 (3 + 4r h_3') \\
	&\quad + 3 H'\left(-8 + 12r h_3' + r^2\left(-6 H'' + h_3''\right)\right) + r\left((6 + 7r h_3') H'' - 4 h_3'' + 2r H'''\right)\Big)\Bigg), \\
	R_3 &= -8 + r\Big(20 r^3 (H')^4 - 3 r^2 (H')^3 (2 + 11r h_3') \\
	&\quad + r (H')^2\left(-138 + r\left(104 h_3' - 64r H'' + 9r h_3''\right)\right) \\
	&\quad + 4r\left(H''\left(17 - 14r h_3' + 5r^2 H''\right) + 4 h_3'' - 4r H'''\right) \\
	&\quad + 2 H'\left(76 + r h_3'\left(-40 + 21r^2 H''\right) + 2r^2\left(11 H'' - 6 h_3'' + 3r H'''\right)\right)\Big),
\end{align*}
\begin{align*}
	T_4 &= -22 + r\Bigg(r^4 (H')^5 + 9 h_3' + 2 r^3 (H')^4 (4 - 3r h_3') \\
	&\quad + r^2 (H')^3\left(-36 + 22r h_3' + 3r^2\left(-2 H'' + h_3''\right)\right) \\
	&\quad + r\Bigg(-4 h_3'' + H''\left(-18 + r h_3'\left(13 - 6r^2 H''\right) + 4r^2\left(2 H'' + h_3''\right)\right) - 2r\left(3 - 2r h_3' + r^2 H''\right) H'''\Bigg) \\
	&\quad + r (H')^2\left(26 + r h_3'\left(-19 + 18r^2 H''\right) + 2r^2\left(-5(2 H'' + h_3'') + r H'''\right)\right) \\
	&\quad + H'\Bigg(23 + r^2\left(H''\left(56 + r^2\left(5 H'' - 3 h_3''\right)\right) + 11 h_3'' + 2r H'''\right) - 3r h_3'\left(2 + 12r^2 H'' + r^3 H'''\right)\Bigg)\Bigg), \\
	T_5 &= -r (-2 + r h_3') \alpha f''' + f''\Bigg(1 + r\Bigg(-r^3 (H')^4 - 2 h_3' + 4 r^2 (H')^3 (-1 + r h_3') \\
	&\quad + 2 H'\left(-6 + r h_3'\left(5 - 3r^2 H''\right) + r^2\left(4 H'' + h_3''\right)\right) \\
	&\quad + r (H')^2\left(16 + r\left(-12 h_3' + 2r H'' - r h_3''\right)\right) \\
	&\quad + r\left(-h_3'' + H''\left(-8 + 6r h_3' + r^2\left(-H'' + h_3''\right)\right) + r (-2 + r h_3') H'''\right)\Bigg)\Bigg).
\end{align*}

\begin{align}
	\label{Napp}
	\mathcal{N}(t) = & -t^3\Bigg[ t^3 f''(t)\Big(-q_1 + 4q_2\big(f''(t)\big)^2\Big) \nonumber\\
	& -4q_2\big(f'(t)\big)^3\big(-4+3t H'(t)\big)\Big(-12 + t\big(H'(t)(-6+7t H'(t))-10t H''(t)\big)\Big) \nonumber\\
	& +4q_2 t\big(f'(t)\big)^2\bigg[f''(t)\Big(28 + t\big(H'(t)(-76+37t H'(t))-10t H''(t)\big)\Big)+2t\big(4-3t H'(t)\big)f^{(3)}(t)\bigg] \nonumber\\
	& +t^2 f'(t)\bigg(2q_1 + t H'(t)\Big(q_1 - 52q_2\big(f''(t)\big)^2\Big)+8q_2 f''(t)\Big(7f''(t)+t f^{(3)}(t)\Big)\bigg)\Bigg] \nonumber\\
	& -32q_2 f(t)^3\Big[\big(-1+t H'(t)\big)^2 - t^2 H''(t)\Big] \nonumber\\
	& \quad \times\Big[5 + t\Big(-t\big(H'(t)\big)^2 + t^2\big(H'(t)\big)^3 -5H'(t)\big(1+t^2 H''(t)\big) \nonumber\\
	& \qquad + t\big(3H''(t)+2t H^{(3)}(t)\big)\Big)\Big]\nonumber\\
	& \quad +16q_2 f(t)^2 t\bigg\{-t\bigg[2t\Big(-\big(-1+t H'(t)\big)^2 + t^2 H''(t)\Big)f^{(3)}(t) \nonumber\\
	& \quad + f''(t)\bigg(-1 + t\Big(4t^2\big(H'(t)\big)^3 + t^3\big(H'(t)\big)^4 \nonumber\\
	& \qquad + H'(t)\big(12-8t^2 H''(t)\big) -2t\big(H'(t)\big)^2\big(8+t^2 H''(t)\big) \nonumber\\
	& \qquad + t\Big(H''(t)\big(8+t^2 H''(t)\big) + 2t H^{(3)}(t)\Big)\Big)\bigg)\bigg] \nonumber\\
	& \quad + f'(t)\bigg[-22 + t\Big(8t^3\big(H'(t)\big)^4 + t^4\big(H'(t)\big)^5 \nonumber\\
	& \qquad -6t^2\big(H'(t)\big)^3\big(6+t^2 H''(t)\big) +2t\big(H'(t)\big)^2\Big(13 -10t^2 H''(t) + t^3 H^{(3)}(t)\Big) \nonumber\\
	& \qquad +2t\Big(H''(t)\big(-9+4t^2 H''(t)\big) - t\big(3+t^2 H''(t)\big)H^{(3)}(t)\Big) \nonumber\\
	& \qquad + H'(t)\Big(23 + t^2\big(H''(t)(56+5t^2 H''(t)) + 2t H^{(3)}(t)\big)\Big)\Big)\bigg]\bigg\}+2f(t) t^2\bigg[q_1 t^2\big(1+t H'(t)\big) \nonumber\\
	& \quad +4q_2\bigg(t^2 f''(t)\Big[f''(t)\big(5 + t(-H'(t)(3+2t H'(t)) + 2t H''(t))\big) + 2t f^{(3)}(t)\Big] \nonumber\\
	& \qquad + \big(f'(t)\big)^2\bigg[4 + t\Big(3t^2\big(H'(t)\big)^3 -10t^3\big(H'(t)\big)^4 \nonumber\\
	& \qquad -2t H''(t)\big(17+5t^2 H''(t)\big) + t\big(H'(t)\big)^2\big(69+32t^2 H''(t)\big) \nonumber\\
	& \qquad +8t^2 H^{(3)}(t) -2H'(t)\big(38+11t^2 H''(t)+3t^3 H^{(3)}(t)\big)\Big)\bigg] \nonumber\\
	& \qquad +2t f'(t)\bigg(t\Big(3 - t\big(H'(t) + t(H'(t))^2 - t H''(t)\big)\Big)f^{(3)}(t) \nonumber\\
	& \qquad + f''(t)\Big[6 + t\big(-6t(H'(t))^2 + 7t^2(H'(t))^3 \nonumber\\
	& \qquad -3H'(t)\big(4+3t^2 H''(t)\big) + t\big(3H''(t) + t H^{(3)}(t)\big)\big)\Big]\bigg)\bigg)\bigg].
\end{align}

	\section{Wald Entropy Formula for the \texorpdfstring{$R^2F^2$}{R2F2} Theory}
	\label{app:B2}
	
	For the Lagrangian \eqref{action}, the Wald entropy \cite{Wald:1993nt} is
	\begin{equation}
		S=-2\pi\int_{\mathcal{H}}d^2x\sqrt{\sigma}\,
		\frac{\partial\mathcal{L}}{\partial R_{\mu\nu\rho\sigma}}
		\epsilon_{\mu\nu}\epsilon_{\rho\sigma}.
	\end{equation}
	The relevant derivative is
	\begin{equation}
		\frac{\partial\mathcal{L}}{\partial R_{\mu\nu\rho\sigma}}
		=\frac{1}{2}\left(\frac{1}{\kappa}+2q_2RF^2\right)
		\left(g^{\mu\rho}g^{\nu\sigma}-g^{\mu\sigma}g^{\nu\rho}\right),
	\end{equation}
	where $F^2\equiv F^{(a)}_{\mu\nu}F^{(a)\mu\nu}$. Using
	\begin{equation}
		\epsilon_{\mu\nu}\epsilon_{\rho\sigma}
		\left(g^{\mu\rho}g^{\nu\sigma}-g^{\mu\sigma}g^{\nu\rho}\right)=-2,
	\end{equation}
	we find
	\begin{align}
		S&=2\pi\int_{\mathcal{H}}d^2x\sqrt{\sigma}
		\left(\frac{1}{\kappa}+2q_2RF^2\right)\nonumber\\
		&=\frac{2\pi}{\kappa}\frac{r_h^2}{L^2}V
		\left[1+2\kappa q_2RF^2\big|_{r_h}\right]+\mathcal{O}(q_2^2),
	\end{align}
	and therefore
	\begin{equation}
		\label{sW-app}
		s=\frac{S}{V}=\frac{2\pi}{\kappa}\frac{r_h^2}{L^2}
		\left[1+2\kappa q_2R(r_h)F^2(r_h)\right]+\mathcal{O}(q_2^2),
	\end{equation}
	which is Eq.~(\eqref{entropy_density}) of the main text. In the limit $q_2\to 0$, this reduces to the standard Bekenstein--Hawking entropy density.

	%-----------------------------------------------------------------------------	

\end{document}